\documentclass[aps,prd,twocolumn,superscriptaddress,nofootinbib,floatfix]{revtex4-2}
\usepackage[utf8]{inputenc}
\usepackage[T1]{fontenc}
\usepackage{amsmath,amssymb,graphicx,xcolor,mathpazo,placeins}
\usepackage[colorlinks=true,linkcolor=blue,citecolor=blue,urlcolor=blue]{hyperref}
\usepackage{orcidlink}
\newcommand{\dd}{\mathrm{d}}

\begin{document}
\title{Periodic orbits and gravitational waveforms around rapidly rotating Ellis--Bronnikov wormholes: throat signatures beyond the Kerr bound}

\author{Takol Tangphati \,\orcidlink{0000-0002-6818-8404}}
\email{takoltang@gmail.com}
\affiliation{School of Science, Walailak University, Thasala, Nakhon Si Thammarat, 80160, Thailand}
\affiliation{Research Center for Theoretical Simulation and Applied Research in Bioscience and Sensing, Walailak University, Thasala, Nakhon Si Thammarat, 80160, Thailand}

\author{Phongpichit Channuie \,
\orcidlink{0000-0003-4489-1207}}
\email{phongpichit.ch@mail.wu.ac.th}
\affiliation{School of Science, Walailak University, Thasala, Nakhon Si Thammarat, 80160, Thailand}

\author{Ayan Banerjee \orcidlink{0000-0003-3422-8233}} 
\email{ayanbanerjeemath@gmail.com}
\affiliation{Department of Mathematics, Jadavpur University, Kolkata 700032, West Bengal, India}

\author{Rashed Abu Hammour \,\orcidlink{0009-0003-2066-5552}}
\email{r.abuhammour@ammanu.edu.jo }
\affiliation{Faculty of Technical Education, Hourani Center for Applied Scientific Research, Al-Ahliyya Amman University, Amman, Jordan}

\begin{abstract}
Can a gravitational-wave observation tell a rotating wormhole from a Kerr black hole when their exteriors are almost the same? We answer this for rapidly rotating Ellis–Bronnikov wormholes, the rotating wormholes whose stability has been studied most, using converged spectral solutions of general relativity with a phantom field. These wormholes spin beyond the Kerr bound, $J/M^2 > 1$, yet their exterior approaches extremal Kerr, and we compare each with near-extremal Kerr and with a super-spinning Kerr twin of the same mass and angular momentum. Far from the throat the wormhole and its twin are almost indistinguishable, but the throat changes the orbital dynamics qualitatively: nothing is captured, and bound bodies cross into the other universe and come back. These crossing orbits form new families of periodic orbits that exist neither in Kerr nor in the twin, each with its own zoom-whirl waveform. In extreme-mass-ratio inspirals the small exterior differences accumulate, over a year in the LISA band, into phase differences from the twin of $10^2$ to $10^2$ rad, most of which survives when the flux is made independent of the radial coordinate. Refitting mass and spin with super-spinning Kerr templates absorbs only a small part of this at moderate spin, leaving mismatches of tens of percent, while near extremality the waveform converges to that of extremal Kerr. The rotating drainhole is therefore distinguishable from Kerr at moderate spin, and its stability decides whether it can be observed at all.
\end{abstract}
\maketitle

\section{Introduction}
\label{sec:intro}
Extreme-mass-ratio inspirals (EMRIs), in which a stellar-mass body spirals into a massive compact object over
$10^5$ orbital cycles, map the spacetime of the central object with a precision no other observation reaches.
Periodic orbits are the skeleton of this motion: every bound geodesic of Kerr is close to one of a set of closed
orbits labelled by a rational number $q=w+v/z$, with $z$ zooms, $w$ whirls and $v$ vertices per radial
period~\cite{Levin:2008,Glampedakis:2002}. Over the past two years the periodic orbits and their quadrupole
waveforms have been computed for many black-hole spacetimes beyond Kerr, among them charged and Kerr--Sen black holes, naked singularities, hairy black holes of Horndeski theory, quantum-corrected and polymer black holes, Einstein--{\AE}ther black holes and black holes of bumblebee gravity~\cite{Misra:2010,Babar:2017,Liu:2019,Lin:2023,Tu:2023,Yang:2025,Chen:2025,Lu:2025,Shi:2026}. Periodic orbits that cross a throat
have been classified for the rotating Simpson--Visser geometry~\cite{Bragado:2025}, a Kerr-like metric whose two
sides are mirror images, but not for a rotating wormhole that solves the field equations.

Traversable wormholes are the simplest horizonless alternative. The Ellis--Bronnikov (EB) wormhole of general
relativity with a phantom scalar~\cite{Ellis:1973,Bronnikov:1973} is radially unstable when static: its throat
collapses or inflates within a few light-crossing times~\cite{Gonzalez:2009,Bronnikov:2012,Cremona:2020}.
Rotation changes this. At second order in rotation the unstable mode weakens~\cite{Azad:2024a,Azad:2024b}; the
l$\,\geq2$ sectors of rapidly rotating EB wormholes show no unstable modes~\cite{Khoo:2024}; and nonlinear
evolutions of the rotating drainhole family find that the collapse time grows with spin and that solutions with
throat velocity $v_e=0.749$, $0.799$ and $0.900$ show no growth over the evolved times~\cite{Shirokov:2026a}. In five dimensions
and in the charged case, where the spectrum is known, the two unstable radial modes merge at an exceptional point
and continue as an oscillatory unstable pair whose growth rate is strongly suppressed near
extremality~\cite{BlazquezSalcedo:2026,BlazquezSalcedo:2025,Dzhunushaliev:2013}. Rapidly rotating EB wormholes
are therefore the best available candidates for long-lived rotating wormholes, though not proven stable ones.

Their orbits are known only in part. The equatorial circular orbits and epicyclic frequencies of symmetric rotating
EB wormholes were mapped in Ref.~\cite{Deligianni:2021a}, those of the Teo family in
Ref.~\cite{Deligianni:2021b}, and circular orbits at a throat were classified in Ref.~\cite{Gjorgjieski:2025}.
Bound orbits that pass between the two universes were already shown for rotating Ellis wormholes in
Refs.~\cite{Kleihaus:2014,Chew:2016}, which also followed light rays through the throat of a non-symmetric one.
Gravitational radiation from a test body has been computed for a particle on a circular orbit around a
non-rotating thin-shell wormhole~\cite{Biswas:2026}, and the passage of a black hole through the throat of a
static thin-shell wormhole was shown to leave gaps and ``anti-chirps'' in its signal~\cite{Dent:2021}, following
the orbit classes that Ref.~\cite{Diemer:2013} derived for Schwarzschild and Kerr thin-shell wormholes.

In this paper we compute the periodic orbits and the gravitational waveforms of a test body around the rotating
drainhole family with $v_e=0.75$--$0.95$, stationary solutions that include the spins at which the nonlinear
evolutions see no growth, and compare
each wormhole with near-extremal Kerr and with a super-spinning Kerr spacetime of the same mass and angular
momentum. All these wormholes have $J/M^2>1$, so the second comparison separates the effect of exceeding the Kerr
bound from the remaining differences between the wormhole and a Kerr-like exterior of equal $M$ and $J$: those of the
throat itself and of the exterior functions near it. We find that the wormhole leaves the circular orbits almost unchanged but
extends the range of periodic orbits beyond that of its twin, the most precessing of them passing into the other
universe and returning, and that at fixed mass and angular momentum its inspiral differs in phase from that of the
twin by an amount that mass and spin refits reduce but do not remove. Because the two universes of the drainhole
are not mirror images, a crossing orbit is characterised by its full return, not by half legs as in the
reflection-symmetric case~\cite{Bragado:2025}. Following particles and light rays off the equator
in the full metric, we show in three dimensions how the inclination decides whether they reach the throat. Whether this off-equatorial motion is integrable, and what the same wormholes look like to light, is the subject of a companion paper~\cite{Tangphati:paper3}; here we assume regular motion and ask how it differs from Kerr. Because the stability of these wormholes is not
established, we also state the growth rate that an EMRI observation requires and where it falls against the
spins at which the throat is detectable.

Section~\ref{sec:model} presents the rotating wormholes and their validation, Sec.~\ref{sec:methods} the orbits,
waveforms and data-analysis tools, Sec.~\ref{sec:results} the equatorial results, Sec.~\ref{sec:3d} the
three-dimensional trajectories, and Sec.~\ref{sec:discussion} their
interpretation and our conclusions. We use $G=c=1$ and the signature $(-,+,+,+)$.

\section{Rotating Ellis--Bronnikov wormholes}
\label{sec:model}
We consider general relativity with a phantom scalar,
\begin{equation}
S=\frac{1}{16\pi}\int \dd^4x\sqrt{-g}\,\left(R+2g^{\mu\nu}\partial_\mu\psi\,\partial_\nu\psi\right),
\label{eq:action}
\end{equation}
and stationary axisymmetric wormholes with the line element~\cite{Kleihaus:2014,Chew:2016}
\begin{eqnarray}
\dd s^2=&-e^{f}\dd t^2+e^{-f}\Big[e^{\nu}\left(\dd\eta^2+h\,\dd\theta^2\right)\nonumber\\
&+h\sin^2\theta\,(\dd\varphi-\omega\,\dd t)^2\Big],
\label{eq:metric}
\end{eqnarray}
where $h=\eta^2+\eta_0^2$, $-\infty<\eta<\infty$ joins the two asymptotically flat regions, and $f$, $\nu$ and
$\omega$ depend on $\eta$ and $\theta$. As $\eta\to+\infty$, $f\to-2\mu_+/\eta$ and $\omega\to2J/\eta^3$, so the mass
of our universe is $M=\mu_+$ and its angular momentum is $J$. As $\eta\to-\infty$, $f\to\gamma$ and
$\omega\to\omega_{-\infty}$; the drainhole family has $\gamma=-2\pi m/\eta_0$, where $m$ is the mass of the static
member. The throat is the surface of minimal area, at $\eta=\eta_{\rm th}$, and its rotation is measured by the
equatorial velocity $v_e=R_e\,\omega(\eta_{\rm th})$, where $R_e$ is its equatorial circumferential radius;
$v_e\to1$ is the extremal-Kerr limit.

We use the converged spectral solutions of the drainhole family ($\eta_0=2$, $\gamma=-\pi$) of
Ref.~\cite{Shirokov:2026a}, deposited with their solver~\cite{Shirokov:zenodo}. The equatorial plane is a
collocation surface of their grid, so on it the metric functions and their $\eta$-derivatives are exact Chebyshev
series. For the four solutions of Table~\ref{tab:bg}, $M$ from the asymptotic fall-off of $f$ agrees with the
stored value to $7\times10^{-7}$, $J$ from that of $\omega$ to within the expected $\mathcal{O}(M/\eta)$
correction, and the Smarr relation $\mu_++\mu_-=2\omega_{-\infty}J$~\cite{Chew:2016} holds to $6\times10^{-11}$.
As an independent check, the circular-orbit and epicyclic frequencies computed from the symmetric family
($\gamma=0$) reproduce the triple resonances of Ref.~\cite{Deligianni:2021a} to $0.1$--$1\%$.

\begin{table}[t]
\caption{Rotating drainhole wormholes used in this work ($\eta_0=2$, $\gamma=-\pi$). $\mu_-$ is the mass parameter
of the far universe, and $f_{\rm th}$ the gravitational-wave frequency at which the sequence of prograde circular
orbits reaches the throat, for $M=10^6M_\odot$. The slower solution with $v_e=0.514$ is shown only to illustrate the trend of $J/M^2$ and the sign change of $\mu_-$ along the family; its circular sequence reaches the throat inside the band, and it is not used below.}
\label{tab:bg}
\begin{ruledtabular}
\begin{tabular}{ccccc}
$v_e$ & $M$ & $J/M^2$ & $\mu_-$ & $f_{\rm th}$ (mHz)\\
\hline
0.514 & 1.865 & 1.188 & $-0.629$ & -- \\
0.749 & 4.110 & 1.080 & 0.147 & 24.1\\
0.809 & 5.653 & 1.048 & 0.594 & 26.3\\
0.900 & 11.680 & 1.013 & 2.091 & 29.4\\
0.950 & 24.632 & 1.003 & 4.946 & 31.0\\
\end{tabular}
\end{ruledtabular}
\end{table}

Every solution of the family has $J/M^2>1$ (Table~\ref{tab:bg}). As $v_e\to1$ the ratio approaches one from above,
as the exterior approaches extremal Kerr. A Kerr black hole with the same $M$ and $J$ therefore does not exist,
and we compare each wormhole with two Kerr spacetimes: near-extremal Kerr with $a=0.998M$ at the same $M$, the
closest astrophysical black hole, and super-spinning Kerr with $a=J/M$, its ``twin'' of equal $M$ and $J$, which is
horizonless and serves only as a control. The difference between a wormhole and its twin
comes from the throat and from the exterior geometry beyond $M$ and $J$, such as $E(\Omega)$ and $R_c(\Omega)$ of
circular orbits; that between the twin and near-extremal Kerr is the effect of $J/M^2>1$.

\section{Orbits, waveforms and signal comparison}
\label{sec:methods}
On the equator, write $N=e^{f}$ and $K=e^{-f}h$, so that $g_{tt}=-N+K\omega^2$, $g_{t\varphi}=-K\omega$,
$g_{\varphi\varphi}=K$ and $g_{\eta\eta}=e^{\nu-f}$. A body with conserved energy and angular momentum per unit
mass, $E=-u_t$ and $L=u_\varphi$, then obeys
\begin{equation}
g_{\eta\eta}\left(\frac{\dd\eta}{\dd\tau}\right)^2=\frac{(E-\omega L)^2}{N}-\frac{L^2}{K}-1,
\label{eq:radial}
\end{equation}
together with $\dd t/\dd\tau=(E-\omega L)/N$ and $\dd\varphi/\dd\tau=\omega(E-\omega L)/N+L/K$. The radial
potential $V(\eta;L)$ is the energy at which the right-hand side of Eq.~\eqref{eq:radial} vanishes. Since $\eta$
covers both universes, a body that crosses the throat needs no special treatment. We integrate the Hamiltonian form
of the equations with an eighth-order Runge--Kutta method (relative and absolute tolerance $10^{-12}$), and compute
the radial period and the azimuthal advance $\Delta\varphi$ also by quadrature between the turning points. We
define the precession of a bound orbit as
\begin{equation}
q=\frac{\Delta\varphi}{2\pi}-1,
\label{eq:q}
\end{equation}
where $\Delta\varphi$ is accumulated over one full radial period, from the outer turning point in our universe to
the inner turning point and back. For an orbit that crosses the throat the inner turning point lies in the other
universe and $\Delta\varphi$ includes the far-side leg; since the two sides are not equivalent, we do not split the
period at the throat. A generic orbit has irrational $q$. A periodic orbit $(z,w,v)$ has $q=w+v/z$~\cite{Levin:2008},
and at fixed $L$ is found by solving Eq.~\eqref{eq:q} for $E$. For Kerr and
super-spinning Kerr, quadrature and integration agree with the closed-form equatorial equations in Boyer--Lindquist
coordinates~\cite{Bardeen:1972} to $10^{-12}$; for the wormholes, eight periodic orbits integrated over $z$ radial
periods return to their starting point in the signed coordinate $\eta$ and in $\varphi$, with $q$ correct to $10^{-11}$, and an evaluation of $q$ from the full two-dimensional solution with
an independent inversion of the metric agrees to $4\times10^{-11}$.

Gravitational waves are computed in the quadrupole approximation. The orbit is mapped to flat space with the
circumferential radius $R_c=\sqrt{g_{\varphi\varphi}}$ of our universe, and for an observer at inclination $\iota$
\begin{equation}
h_+=\frac{\mu}{D}\left(\cos^2\iota\,\ddot I_{xx}-\ddot I_{yy}\right),\qquad
h_\times=\frac{2\mu}{D}\cos\iota\,\ddot I_{xy},
\label{eq:kludge}
\end{equation}
with $I_{ij}=x_ix_j$, $\mu$ the mass of the body and $D$ its distance~\cite{Babak:2007}; the orbit lies in the $xy$ plane, the observer in the $xz$ plane at angle $\iota$ from the $z$ axis, and the polarisation basis is aligned with the $y$ axis. While the body is in the
other universe this expression has no meaning for our observer, and we do not use it there.

For the inspiral we follow prograde circular orbits adiabatically under the quadrupole flux
$\dot E=-(32/5)\,\mu\,R_c^4\Omega^6$ for the energy per unit mass $E$~\cite{Peters:1964}, with the exact geodesic relation $E(\Omega)$ of each
spacetime, for $\mu=10M_\odot$ and $M=10^6M_\odot$. The comparison band runs from $3.26$ to $22.6$ mHz in
gravitational-wave frequency, one year of inspiral for near-extremal Kerr and inside the circular-orbit range of
every spacetime considered. The same band takes $1.08$, $1.05$ and $1.02$ yr for the wormholes with
$v_e=0.75$, $0.81$ and $0.90$, and their twins agree with them to $0.4\%$. It ends below the frequencies at which the
circular sequences reach the throat (Table~\ref{tab:bg}), so these inspirals stay in our universe throughout. We
compare the inspirals in two ways. The first is the phase difference $\Delta\Phi$ accumulated across the band at
fixed $M$ and $J$. The second allows the comparison spacetime to adjust:
from the stationary-phase signals $\tilde h(f)$ we compute the overlap with the sky-averaged LISA noise
$S_n(f)$~\cite{Robson:2019}, maximised over time and phase, and the fitting factor ${\rm FF}$, its maximum over the
template mass and spin. The templates are circular inspirals of super-spinning Kerr or Kerr built in the same way,
with the mass ratio $\mu/M$ held fixed, so that the secondary mass scales with the template mass. The noise is the
instrumental part of the sky-averaged sensitivity of Ref.~\cite{Robson:2019}, without Galactic confusion noise. We
searched masses within a few per cent of the true value and spins $\chi=J/M^2>1$
(super-spinning) or $\chi\leq0.998$ (Kerr), with a coarse scan followed by Nelder--Mead refinement; no best fit lies at the
edge of the mass range, and searches over a narrow and a wider range give the same ${\rm FF}$ to $2\times10^{-10}$
at $v_e=0.90$ and to $5\times10^{-4}$ at $v_e=0.75$--$0.81$. Adding the four-year Galactic confusion noise of
Ref.~\cite{Robson:2019} changes the super-spinning fitting factors by less than $2\times10^{-4}$, and holding the
secondary mass $\mu$ fixed instead lowers them slightly (Table~\ref{tab:mismatch}). These are local searches: they
give a lower bound on ${\rm FF}$ and so an upper bound on the smallest mismatch, not a global optimum. As a guide to
distinguishability only~\cite{Maggio:2021}, we compare the mismatch $1-{\rm FF}$ with $1/(2\rho^2)$, the scale at which
a waveform difference begins to matter for a signal of signal-to-noise ratio $\rho$~\cite{Lindblom:2008}; exceeding
it does not by itself establish detectability. The tabulated and analytic Kerr signals agree to an overlap of
$1-10^{-8}$, and halving the frequency resolution changes overlaps by $3\times10^{-8}$.

\section{Results}
\label{sec:results}
\begin{figure*}[t]
\centering
\includegraphics[width=\textwidth]{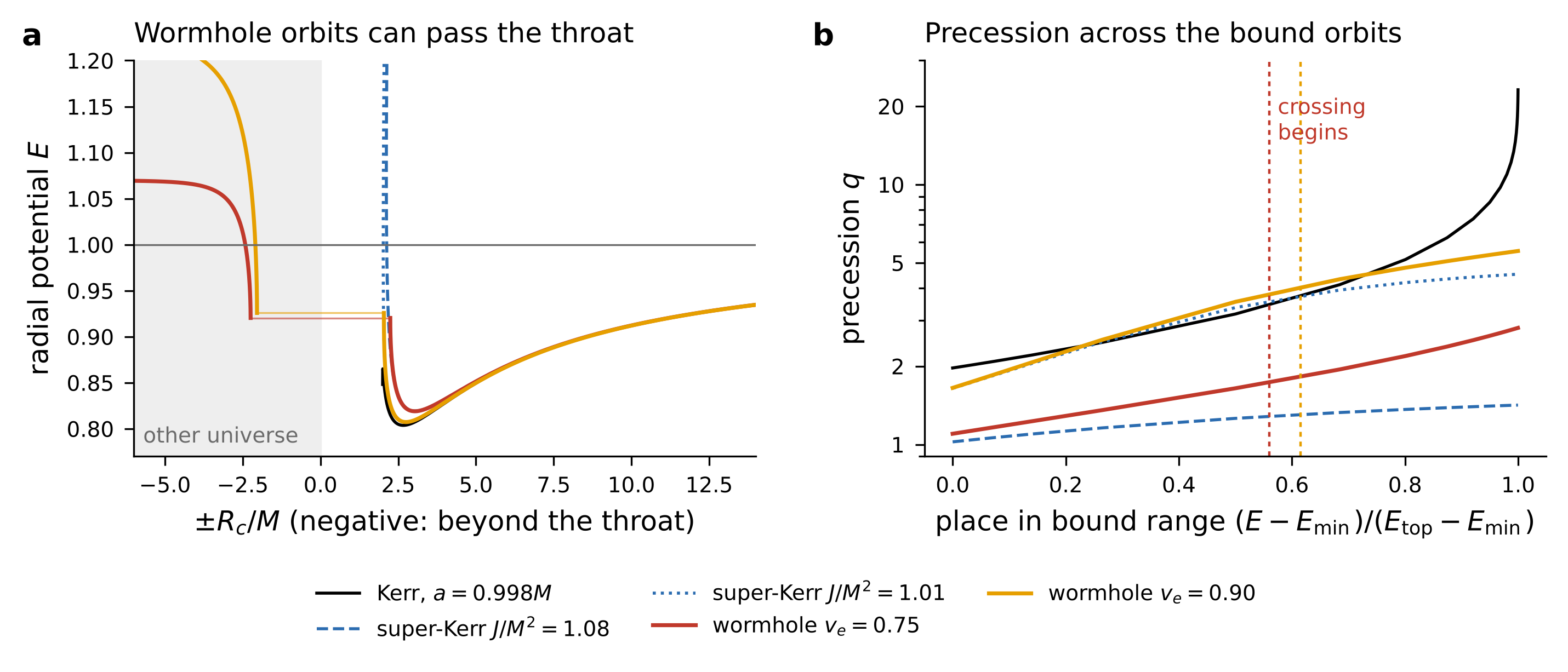}
\caption{Prograde equatorial motion at $L=1.8M$. (a) Radial potential $E(R_c)$ against the signed circumferential
radius, negative in the other universe; thin horizontal segments join the two sides at the throat. (b) Precession
$q$ across the bound range of each spacetime. Black: Kerr, $a=0.998M$. Dashed and dotted blue: super-spinning Kerr
with the mass and angular momentum of the wormhole of the same $J/M^2$. Red and orange: drainhole wormholes with
$v_e=0.75$ and $0.90$. Dotted vertical lines in (b): the energy at the throat, $E=V(\eta_{\rm th})$, above
which wormhole orbits cross into the other universe.}
\label{fig:potential}
\end{figure*}

Figure~\ref{fig:potential}(a) shows the radial potential at $L=1.8M$. Near-extremal Kerr has a capture barrier at
$R_c\simeq2M$, the source of its zoom--whirl behaviour: the precession $q$ diverges at the top of its bound range
[Fig.~\ref{fig:potential}(b)]. Neither the wormholes nor super-spinning Kerr capture at $L\geq1.6M$; at lower $L$ the super-spinning orbits can reach the ring singularity, a case we do not consider. Their circular
orbits are almost identical: the energy at the bottom of the potential well differs between a wormhole and its twin
by about $0.1\%$, and the wormhole curves in Fig.~\ref{fig:potential}(a) lie on those of their twins down to
$R_c\approx2.4M$. Prograde circular orbits of the wormholes with $v_e\geq0.75$ are radially stable down to the
throat, with no innermost stable circular orbit, in agreement with the symmetric family~\cite{Deligianni:2021a}: along each sequence the energy increases monotonically from the throat outward, so ${\rm d}E/{\rm d}R_c$ never vanishes.

\begin{figure*}[t]
\centering
\includegraphics[width=\textwidth]{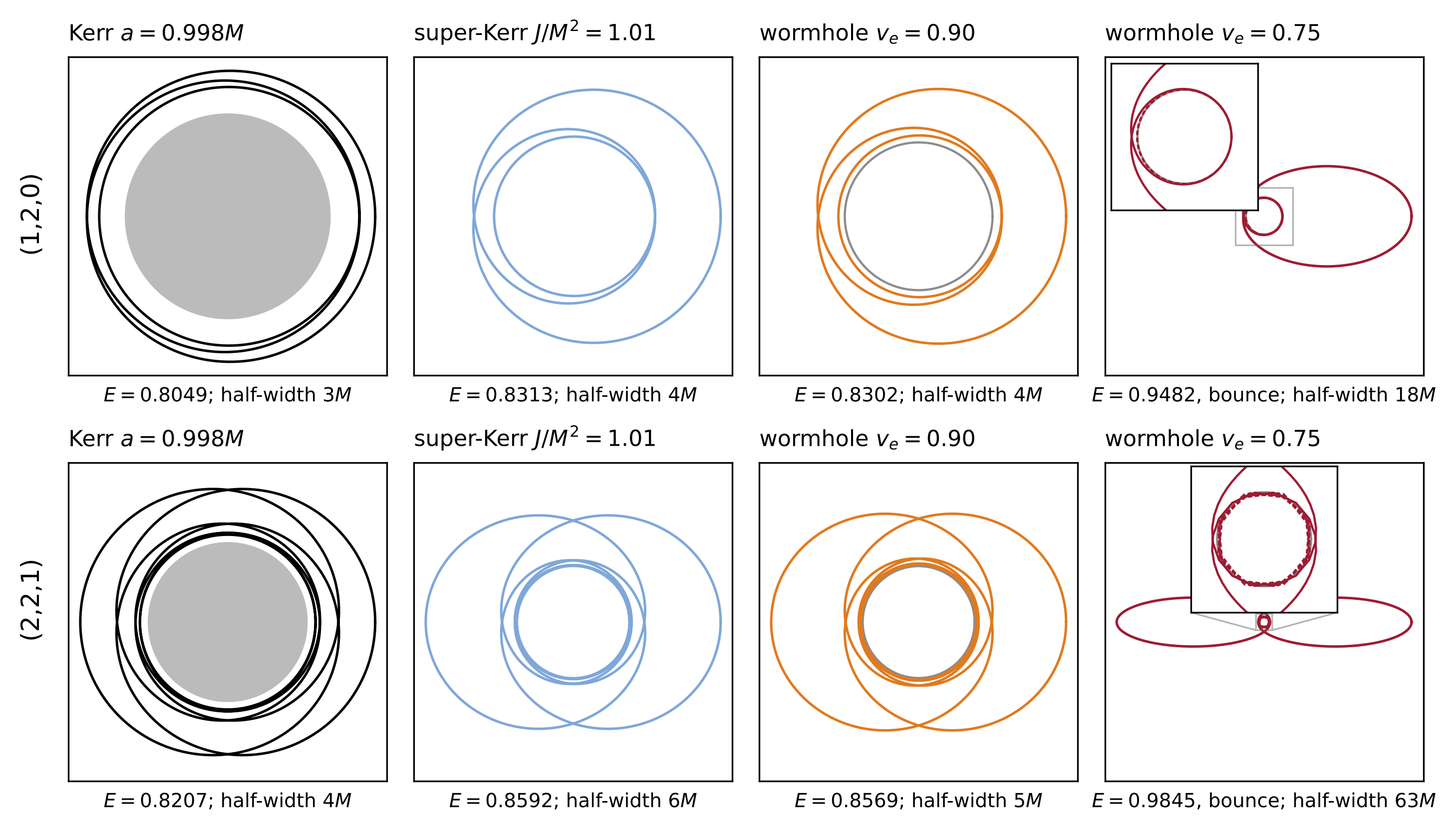}
\caption{Periodic orbits $(1,2,0)$ (top) and $(2,2,1)$ (bottom) at $L=1.8M$, drawn as $(R_c\cos\varphi,R_c\sin\varphi)/M$
over $z$ radial periods. Each panel has its own scale, whose half-width is given below it. Grey disk: horizon of
Kerr; grey circle: throat. Dashed segments of the $v_e=0.75$ bounce orbits lie in the other universe; the insets
zoom on the throat.}
\label{fig:gallery}
\end{figure*}

\begin{figure*}[t]
\centering
\includegraphics[width=\textwidth]{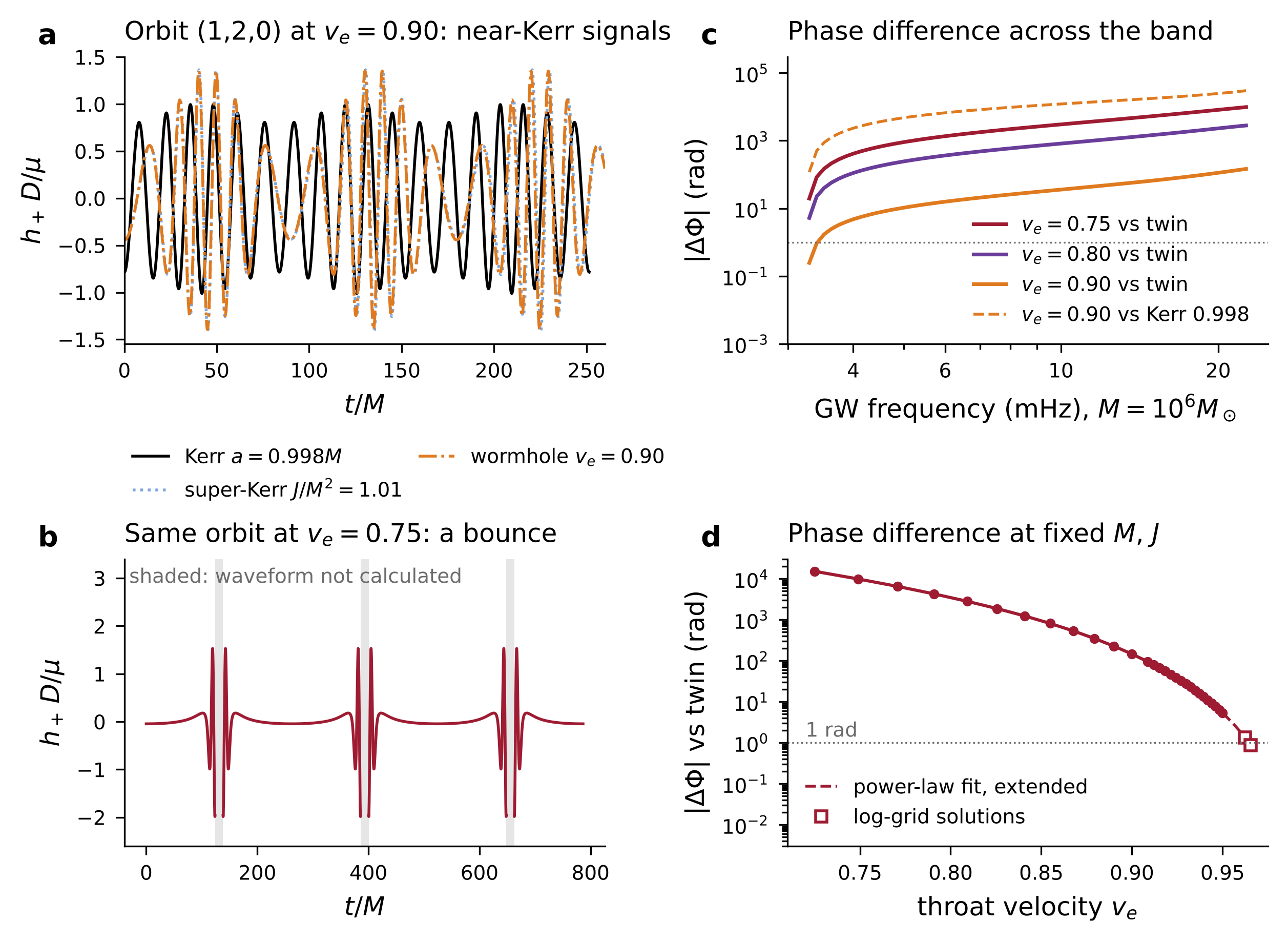}
\caption{(a) Quadrupole waveform $h_+D/\mu$ of the periodic orbit $(1,2,0)$ at $L=1.8M$, inclination $60^\circ$,
for Kerr ($a=0.998M$), super-spinning Kerr ($J/M^2=1.013$) and the $v_e=0.90$ wormhole. (b) The same orbit around the
$v_e=0.75$ wormhole; shaded: waveform not calculated, because the body is in the other universe. (c) Accumulated phase difference at fixed $M$ and $J$ of
circular inspirals across the common band, $\mu=10M_\odot$ and $M=10^6M_\odot$, between each wormhole and its super-spinning twin (solid)
and between the $v_e=0.90$ wormhole and Kerr with $a=0.998M$ (dashed). (d) Phase difference at fixed $M$ and $J$ between each wormhole and its twin over the
whole band against the throat velocity $v_e$, for 27 drainhole solutions of the main sequence (filled) and two
faster solutions on a log-stretched grid (open squares); dashed: power-law fit to the last eight filled solutions,
extended. Dotted: one radian.}
\label{fig:wave}
\end{figure*}

The throat is where the wormholes differ from their twins. The potential falls to a finite value at the throat and
rises again on the far side, at $L=1.8M$ to $E\simeq1.07$ for $v_e=0.75$ and $1.26$ for $v_e=0.90$. A body whose energy
exceeds the value at the throat but not the far-side value passes into the other universe, turns there, and returns.
We call these orbits bounce orbits. They are the rotating, bound counterparts of the two-world orbits of thin-shell
wormholes~\cite{Diemer:2013,Dent:2021}. The far-side value grows with $L$ and drops below one at lower angular
momentum, $L\lesssim1.65M$ for $v_e=0.75$ and $L\lesssim1.35M$ for $v_e=0.90$; a body with energy between it and one
then leaves our universe for good, as every body with $L=0$ does. This is the wormhole counterpart of a plunge.
A larger precession alone does not mark a crossing. At $v_e=0.75$ the bound range extends to $q=2.8$, against
$1.42$ for its twin, but its orbits cross the throat only above $E=V(\eta_{\rm th})=0.9203$, that is for
$q\gtrsim1.733$ [dotted lines in Fig.~\ref{fig:potential}(b)]. At $v_e=0.90$ crossing begins at $E=0.9258$, or
$q\simeq4.03$.

Table~\ref{tab:periodic} lists the periodic orbits at $L=1.8M$. The change with rotation shows most clearly in
their range. At $v_e=0.90$ a wormhole and its twin host the same five low-order orbits, with energies that differ by
$0.1$--$0.3\%$, and none of them reaches the throat. Their full ranges still differ: the bound branch of the twin
ends at $q\simeq4.518$ as $E\to1$, whereas the wormhole continues with crossing orbits such as $(1,5,0)$ at
$E=0.97223$, which turns $0.0887M$ beyond the throat in $\eta$; azimuthal quadrature and direct integration both
give $q=5$ for it. At $v_e=0.75$ the twin hosts none, because its bound range ends
at $q=1.42$, whereas the wormhole hosts all six: $(2,1,1)$ and $(3,1,2)$, at $q=3/2$ and $5/3$, stay in our
universe, and the four with $q\geq7/4$ cross the throat and return; $(4,1,3)$ is the first
crossing orbit in the table. At $L=1.6M$ every orbit with $q\geq2$ is a
bounce orbit. Figure~\ref{fig:gallery} shows two of them. At $v_e=0.90$ the orbits
$(1,2,0)$ and $(2,2,1)$ look like those of the Kerr spacetimes, while at $v_e=0.75$ the same orbits dip through the
throat and reach apocentres of $18M$ and $63M$.

\begin{table}[t]
\caption{Energies of periodic orbits $(z,w,v)$ at $L=1.8M$. ``b'': bounce orbit, whose inner turning point lies in
the other universe. A dash marks an orbit outside the bound range. SK: super-spinning Kerr with the $M$ and $J$ of
the wormhole in the column to its right. Energies are given to five decimals.}
\label{tab:periodic}
\begin{ruledtabular}
\begin{tabular}{cccccc}
$(z,w,v)$ & Kerr $0.998$ & SK$_{0.75}$ & $v_e=0.75$ & SK$_{0.90}$ & $v_e=0.90$\\
\hline
$(2,1,1)$ & -- & -- & 0.88958 & -- & --\\
$(3,1,2)$ & -- & -- & 0.91227 & 0.80894 & 0.80842\\
$(4,1,3)$ & -- & -- & 0.92234\,b & 0.81493 & 0.81430\\
$(1,2,0)$ & 0.80489 & -- & 0.94816\,b & 0.83126 & 0.83022\\
$(2,2,1)$ & 0.82072 & -- & 0.98453\,b & 0.85917 & 0.85689\\
$(3,2,2)$ & 0.82473 & -- & 0.99338\,b & 0.86774 & 0.86485\\
$(1,5,0)$ & 0.85204 & -- & -- & -- & 0.97223\,b\\
\end{tabular}
\end{ruledtabular}
\end{table}

The waveforms of Eq.~\eqref{eq:kludge} reflect this structure [Fig.~\ref{fig:wave}(a,b)]. For the $(1,2,0)$ orbit,
the $v_e=0.90$ wormhole and its twin give nearly the same signal, which differs from that of Kerr. At $v_e=0.75$ the
same orbit is a bounce: long, quiet stretches near apocentre alternate with a sharp burst at each passage of the
throat; while the body is on the far side the waveform is not calculated.

\begin{table}[t]
\caption{Fitting factors of wormhole inspirals over a common band against Kerr-like templates (LISA noise, $3.26$--$22.6$ mHz,
$\mu=10M_\odot$, $M=10^6M_\odot$). ``Twin'': super-spinning Kerr at the true $M$ and $J$, no refit. $\rho_{\min}$:
signal-to-noise ratio at which the mismatch would reach the criterion of Ref.~\cite{Lindblom:2008},
$1/\sqrt{2(1-{\rm FF})}$, an indicative value. SK: super-spinning Kerr. Rows without a note hold $\mu/M$ fixed;
``$\mu$ fixed'' holds the secondary mass fixed instead. The true $J/M^2$ are $1.08009$, $1.04788$ and $1.01303$.}
\label{tab:mismatch}
\begin{ruledtabular}
\begin{tabular}{lccc}
Templates & $v_e=0.75$ & $v_e=0.81$ & $v_e=0.90$\\
\hline
Twin, no refit & 0.052 & 0.106 & 0.486\\
SK, $M$, $J/M^2$ free & 0.556 & 0.700 & 0.968\\
\quad best fit $M_{\rm fit}/M$ & 0.99894 & 0.99965 & 0.99997\\
\quad best fit $J/M^2$ & 1.07424 & 1.04623 & 1.01294\\
SK, $\mu$ fixed & 0.553 & 0.694 & 0.964\\
Kerr $a\leq0.998M$, $M$ and $a$ free & 0.091 & 0.107 & 0.163\\
$\rho_{\min}$ (SK refit) & 1.1 & 1.3 & 3.9\\
\end{tabular}
\end{ruledtabular}
\end{table}

At fixed $M$ and $J$ the phase difference $\Delta\Phi=\Phi_{\rm WH}-\Phi_{\rm twin}$
between a wormhole and its twin across the band is $-9.8\times10^3$ rad at $v_e=0.75$, $-2.8\times10^3$ rad at $v_e=0.81$ and
$-146$ rad at $v_e=0.90$ [Fig.~\ref{fig:wave}(c)]; most of it accumulates in the last months, at the highest
frequencies. Since the inspirals never reach the throat, this difference measures how the exterior of the
wormhole, through $E(\Omega)$ and $R_c(\Omega)$, departs from that of its twin; it is not a contribution of the
throat alone. Against near-extremal Kerr the difference is $3.0\times10^4$ rad even at $v_e=0.90$, and comes mainly
from $J/M^2>1$. Over the whole drainhole family [Fig.~\ref{fig:wave}(d)] the phase difference at fixed $M$ and
$J$ falls steeply with spin, to $5.2$ rad at $v_e=0.950$, the fastest solution of the main sequence used in
Fig.~\ref{fig:wave}(d). A power law $(1-v_e)^{4.8}$ fitted to its last eight solutions ($v_e=0.935$--$0.950$)
reaches one radian at $v_e\simeq0.9645$. Two faster solutions of the same family, computed on a log-stretched
grid and published with the same data~\cite{Shirokov:zenodo}, test this directly: at $v_e=0.9622$ and $0.9654$
the phase difference is $1.34$ and $0.87$ rad, so it crosses one radian near $v_e\simeq0.964$, or
$J/M^2-1\simeq1.6\times10^{-3}$. It is a fixed-parameter estimate and does not set a detection limit after
refitting. Below $v_e\approx0.72$ the circular-orbit sequence reaches the throat before the end
of the band.

The flux depends on the flat-space radius $R_c$, which is defined from $g_{\varphi\varphi}$ in different
coordinates for the wormhole and for Kerr, so part of $\Delta\Phi$ could come from this choice. We therefore repeated
the calculation with the coordinate-independent leading-order flux $\dot E=-(32/5)\,\mu\,(M\Omega)^{10/3}/M^2$, in
which the spacetimes differ only through the invariant relation $E(\Omega)$. The phase difference at fixed $M$ and $J$
becomes $-6.3\times10^3$, $-1.9\times10^3$ and $-118$ rad at $v_e=0.75$, $0.81$ and $0.90$, so this relation carries
$65$, $69$ and $81\%$ of the difference, and $86$--$87\%$ for $v_e=0.947$--$0.965$. The one-radian crossing moves
from $v_e\simeq0.9644$ to $0.9634$. The super-spinning fitting factors become $0.48$, $0.74$ and $0.978$, so the
mismatch after refitting stays at $0.26$--$0.52$ for $v_e=0.75$--$0.81$ and at $0.02$ for $v_e=0.90$. The results
of this section are therefore not an artefact of the radial coordinate.

\begin{figure*}[t]
\centering
\includegraphics[width=\textwidth]{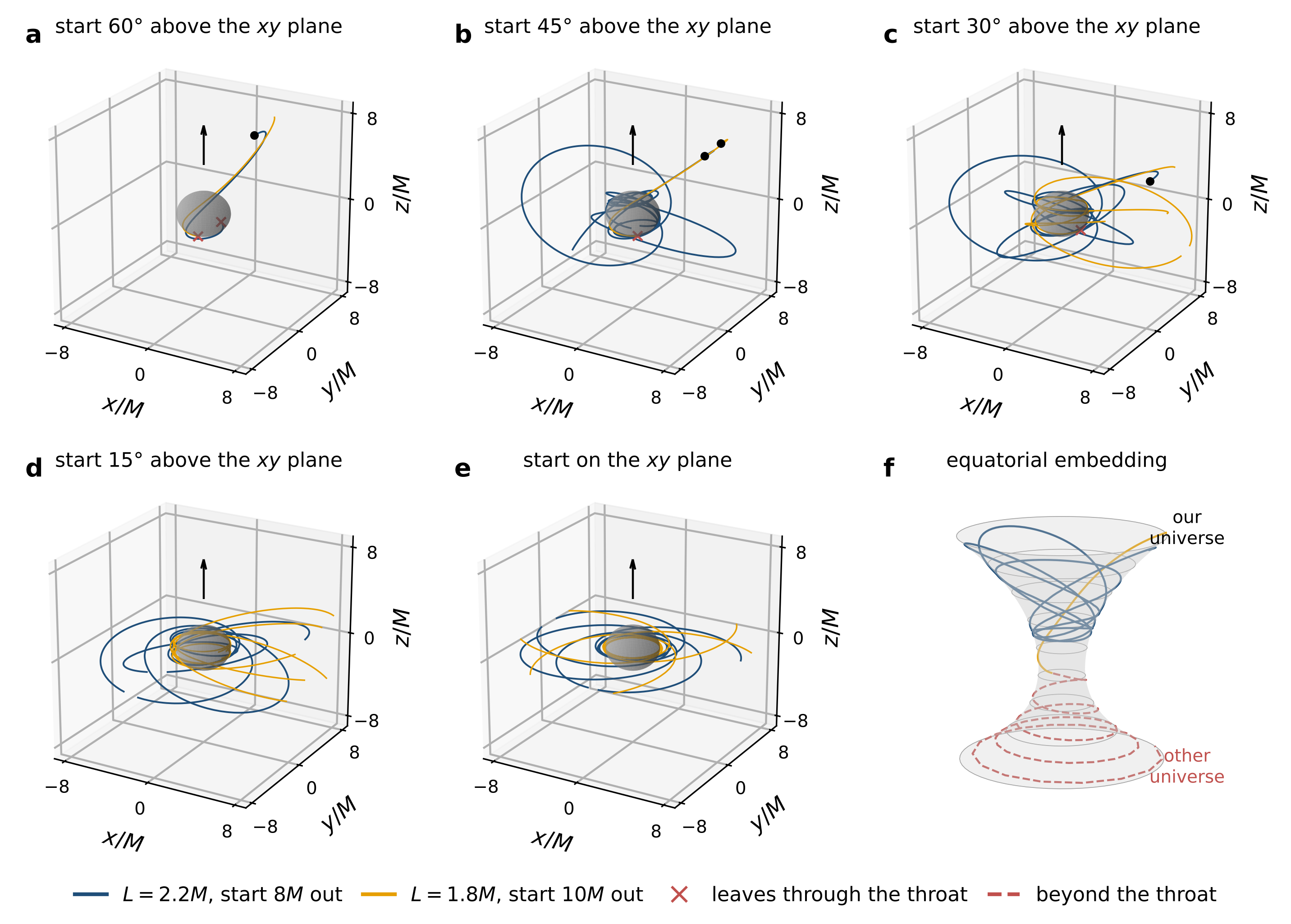}
\caption{Massive bodies around the $v_e=0.75$ drainhole, released at rest in $\eta$ and $\theta$ at inclination $i$
above the $xy$ (equatorial) plane, with $L_z=L\cos i$: $L=2.2M$ at $8M$ outside the throat (blue) and $L=1.8M$ at
$10M$ (orange). (a)--(e) Our universe, at the areal radius $e^{-f/2}\sqrt h$; grey: the throat; arrow: the rotation
axis; dots: starting points; crosses: where an orbit leaves through the throat; the far-side excursions of bounce orbits, at most $0.4M$ in
$\eta$ (Table~\ref{tab:launch}), are too small to show at this scale. Bound orbits are drawn up to
coordinate time $500M$. (f) Embedding of the equatorial plane, our universe above and the other below, with the
orbits $(L,i)=(1.8M,60^\circ)$ and $(2.2M,0)$ mapped by $(\eta,\varphi)$; dashed: the other universe.}
\label{fig:traj3dm}
\end{figure*}

\begin{figure*}[t]
\centering
\includegraphics[width=\textwidth]{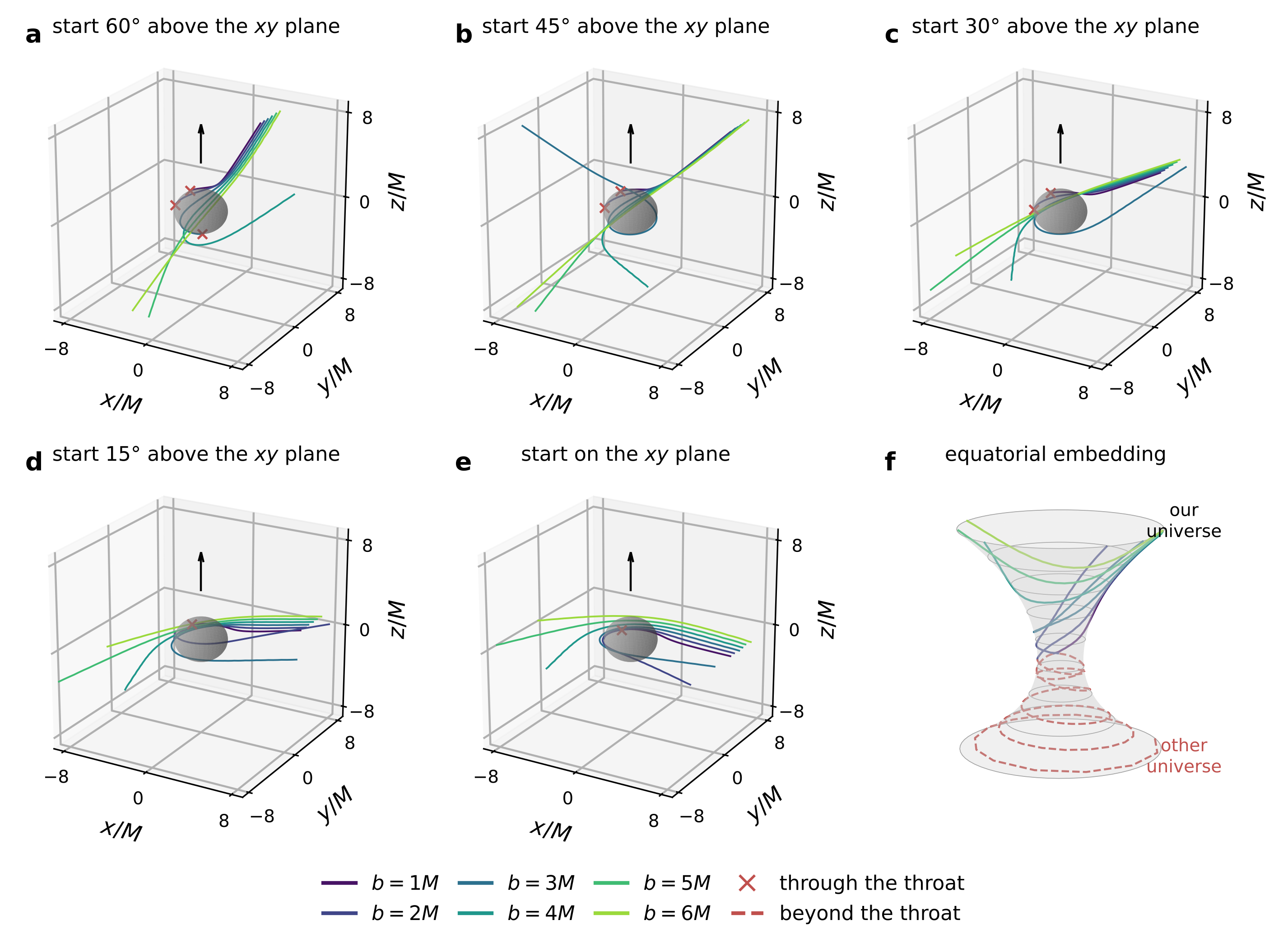}
\caption{Light rays around the $v_e=0.75$ drainhole, sent inward from $30M$ outside the throat at inclination $i$
with $p_\theta=0$ and $L_z=b\cos i$, for $b=1$--$6M$. (a)--(e) As in Fig.~\ref{fig:traj3dm}; crosses mark rays that
pass through the throat. (f) The equatorial rays on the embedding of the equatorial plane; dashed: the other
universe.}
\label{fig:traj3dl}
\end{figure*}

\begin{table*}[t]
\caption{Launches of Fig.~\ref{fig:traj3dm}: axial angular momentum $L_z$ and energy $E$ for each inclination $i$,
and the outcome (``ours'': stays in our universe, with the closest approach to the throat in $\eta$; ``bounce'':
crosses the throat and returns, with the depth of its turning point beyond the throat in $\eta$; ``escape'': leaves into the other universe).}
\label{tab:launch}
\begin{ruledtabular}
\begin{tabular}{rcccccc}
 & \multicolumn{3}{c}{$L=2.2M$, released at $8M$} & \multicolumn{3}{c}{$L=1.8M$, released at $10M$}\\
$i$ & $L_z/M$ & $E$ & outcome & $L_z/M$ & $E$ & outcome\\
\hline
$60^\circ$ & 1.100 & 0.9141 & escape & 0.900 & 0.9204 & escape\\
$45^\circ$ & 1.556 & 0.9150 & bounce, $0.07M$ & 1.273 & 0.9208 & escape\\
$30^\circ$ & 1.905 & 0.9156 & ours, $0.62M$ & 1.559 & 0.9210 & bounce, $0.39M$\\
$15^\circ$ & 2.125 & 0.9160 & ours, $0.91M$ & 1.739 & 0.9212 & bounce, $0.08M$\\
$0$ & 2.200 & 0.9161 & ours, $0.99M$ & 1.800 & 0.9212 & shallow bounce, $0.004M$\\
\end{tabular}
\end{ruledtabular}
\end{table*}

A comparison at equal $M$ and $J$ overstates what a search could detect, since templates of different mass and spin
can absorb part of the difference. Table~\ref{tab:mismatch} gives the fitting factors. Refitting $M$ and $J/M^2$
with super-spinning Kerr templates raises the overlap at $v_e=0.90$ from $0.49$ to $0.97$, with best-fit
mass lower by $3\times10^{-5}$ and $J/M^2=1.01294$ against $1.01303$, and leaves a mismatch of $0.032$; at
$v_e=0.75$--$0.81$ the mismatch stays at $0.30$--$0.44$. Near-extremal
Kerr templates with $a\leq0.998M$ do much worse, with ${\rm FF}\leq0.16$. The best-fitting super-spinning templates underestimate
$J/M^2$ by $10^{-4}$ at $v_e=0.90$ and by $6\times10^{-3}$ at $v_e=0.75$. For comparison, the signals have $\rho=138$--$146$
at a distance of $1$ Gpc, so by the criterion above the residual mismatches would matter at
signal-to-noise ratios of a few, an indication that a full parameter-estimation study would have to confirm.

\section{Three-dimensional trajectories}
\label{sec:3d}
Off the equator the metric~\eqref{eq:metric} depends on $\theta$ through $f$, $\nu$ and $\omega$, so we integrate
the geodesic equations in $(t,\eta,\theta,\varphi)$ directly, with the Hamiltonian
\begin{equation}
\mathcal{H}=\tfrac12\left[e^{f-\nu}\left(p_\eta^2+\frac{p_\theta^2}{h}\right)-\frac{(E-\omega L_z)^2}{e^{f}}
+\frac{e^{f}L_z^2}{h\sin^2\theta}\right],
\label{eq:H3d}
\end{equation}
equal to $-1/2$ for a massive body and $0$ for light, and with $E$ and $L_z=u_\varphi$ conserved. The fields and
their $\eta$ and $\theta$ derivatives come from the full two-dimensional Chebyshev series of the $v_e=0.75$
solution, which reproduces the stored fields to $10^{-14}$, and $\mathcal{H}$ is conserved to $4\times10^{-10}$
along every trajectory shown. Trajectories are drawn at the areal radius $R=e^{-f/2}\sqrt h$, and the part in the
other universe on the embedding of the equatorial plane, whose upper and lower sheets are the two universes.

The outcome is set by the centrifugal term $e^{f}L_z^2/(h\sin^2\theta)$ of Eq.~\eqref{eq:H3d} at the throat. A
body released at rest in $\eta$ and $\theta$ at inclination $i$, with $L_z=L\cos i$, meets a lower barrier there
than the equatorial body with the same $L$, so the inclination decides whether it reaches the throat
(Fig.~\ref{fig:traj3dm}, Table~\ref{tab:launch}). For $L=2.2M$ released $8M$ outside the throat, the closest
approach shrinks from $0.99M$ at $i=0$ to $0.62M$ at $30^\circ$; at $45^\circ$ the body bounces $0.07M$ beyond the
throat, and at $60^\circ$ it leaves our universe. For $L=1.8M$ the equatorial orbit already makes a shallow bounce,
$0.004M$ deep, because its energy $0.92122$ lies just above the crossing threshold $0.92032$; the orbits at
$15^\circ$ and $30^\circ$ bounce and those at $i\geq45^\circ$ escape, since the rest energy far on the other side is
below their $E\simeq0.92$. Light behaves in the same way (Fig.~\ref{fig:traj3dl}): the impact parameter that
separates rays transmitted through the throat from rays scattered back grows from between $1M$ and $2M$ on the
equator to between $3M$ and $4M$ at $i=60^\circ$, so the throat transmits a wider cone of light at high latitude.
On the embedding surface the other universe opens much faster than ours, its areal radius reaching $120M$ only $25M$
beyond the throat because $f\to\gamma=-\pi$, and transmitted bodies and rays keep winding in $\varphi$ because the far
universe rotates with $\omega_{-\infty}$. Light rays through a non-symmetric rotating Ellis wormhole were drawn on
such an embedding in Ref.~\cite{Chew:2016} for zero angular momentum and $v_e>1$; here they carry angular momentum,
start off the equator and probe a solution with $v_e<1$. The integrability of this motion, its light rings and the
images of these wormholes are studied in Ref.~\cite{Tangphati:paper3}.

\section{Discussion and conclusions}
\label{sec:discussion}
Rapidly rotating Ellis--Bronnikov wormholes of the drainhole family exceed the Kerr bound, with $J/M^2$ between
$1.08$ at $v_e=0.75$ and $1.003$ at $v_e=0.95$, and the circular orbits of Ref.~\cite{Deligianni:2021a} already
showed that they mimic extremal Kerr far from the throat. Our results locate where the mimicry fails. Two effects are
at work, and the super-spinning control separates them. The first is that the wormholes exceed the Kerr bound; it
shifts every orbit and dominates the comparison with near-extremal Kerr, but taken alone it would be absorbed into a
spin measurement outside the range allowed for black holes. The second is the throat and the geometry near it.
It leaves circular orbits unchanged to about $0.1\%$ but extends the range of eccentric orbits: at $v_e=0.75$ the
wormhole hosts periodic orbits up to $q=2.8$ that its twin cannot, and the most precessing of them pass into the
other universe and return, and the circular sequence ends at the throat instead of at an innermost stable orbit. Off the equator the throat is easier to reach:
a body or light ray launched at higher inclination with the same initial-data parameter has less axial angular
momentum and passes through where its equatorial counterpart stays in our universe. Unlike the two-world orbits of thin-shell and reflection-symmetric wormholes~\cite{Diemer:2013,Dent:2021,Bragado:2025},
these are periodic orbits of a rotating wormhole that solves the field equations and whose two sides differ. Across the common band of a $10^6M_\odot$ wormhole, the phase difference at fixed $M$ and $J$ ranges from
$9.8\times10^3$ rad at $v_e=0.75$ to $146$ rad at $v_e=0.90$ and crosses one radian near $v_e\simeq0.964$;
after refitting mass and spin with super-spinning templates the mismatch is $0.03$--$0.44$.

These signatures matter only if the wormhole lives long enough. An observation of one year requires the radial
growth rate to satisfy $\omega_IM\lesssim1.6\times10^{-7}$ for $M=10^6M_\odot$ ($6\times10^{-7}$ for
$4\times10^6M_\odot$), and survival for $1$ Gyr requires $\omega_IM\lesssim10^{-16}$. Three of the spins used
here, $v_e=0.749$, $0.799$ and $0.900$, are those at which the nonlinear evolutions of Ref.~\cite{Shirokov:2026a} saw
no growth, but those evolutions bound the growth rate only at roughly the inverse of the evolved time, many orders of
magnitude above either value. The five-dimensional and charged analogues, in which the growth rate falls steeply
towards extremality~\cite{BlazquezSalcedo:2026,BlazquezSalcedo:2025}, suggest that a one-year EMRI would require a
spin close to extremality, where the phase difference at fixed $M$ and $J$ falls below one radian. In addition,
above $v_e\approx0.46$ the throat lies inside an ergoregion~\cite{Shirokov:2026a}, where the ergoregion instability
of horizonless rotating objects may act~\cite{Friedman:1978,Cardoso:2008,Maggio:2019}. Radially stable throats in GR
are known for other supports, such as trapped ghosts~\cite{Bronnikov:2026}, but only without rotation, and binaries
of static phantom throats do not survive long enough to inspiral~\cite{Shirokov:2026b}. Our signatures should
therefore be read as the signal that rapidly rotating wormholes would produce if they live long enough.

The waveform model has the limits common to kludge studies~\cite{Babak:2007}. The flux is quadrupolar, and
near the top of the band it is not accurate in absolute terms: for Kerr with $a=0.999M$ the exact flux is $0.20$,
$0.36$ and $0.64$ times the leading-order quadrupole value at the innermost stable orbit and at $1.2$ and $2$ times its
radius~\cite{FinnThorne:2000}. The absolute phases and the one-year duration of the band are therefore uncertain by
factors of a few, whereas the comparison between a wormhole and its twin, which share the same flux formula and
nearly the same exterior, is much less affected. In addition, the orbits
behind the waveforms are equatorial and the inspirals circular, there is no self-force, and the templates vary only mass and spin. The
quadrupole formula ignores waves reflected at the throat, whose effect on the flux Ref.~\cite{Biswas:2026} computed
for a non-rotating wormhole, and it says nothing about the signal while the body is on the far side. The fitting
factors come from a search over a finite range of mass and spin, so they are lower bounds, although widening that
range did not change the super-spinning fits. These limits affect the size of the mismatch but not its origin,
mainly the difference between the invariant relations $E(\Omega)$ of a wormhole and of its twin at the highest
frequencies of the band. The off-equatorial
trajectories are shown for one wormhole and a few initial conditions; the regular and non-integrable regions
of this motion are mapped in the companion paper~\cite{Tangphati:paper3}. So is the question whether a single
throat parameter of the rotating Simpson--Visser geometry could reproduce all the crossing orbits of
Table~\ref{tab:periodic}. Two calculations would settle the open questions. A radial stability
calculation for rapidly rotating EB wormholes would decide which spins live long enough, and a waveform and
parameter-estimation study with full templates would decide whether the differences found here can be detected.

\FloatBarrier
\begin{acknowledgments}
T.~Tangphati acknowledges COST action CA21106 and CA22113.
\end{acknowledgments}
\section*{Data availability}
The data that support the findings of this article are available from the authors upon reasonable request.
\bibliography{refs}
\end{document}